\documentclass[aip,amsmath,amssymb,reprint,floatfix,showkeys]{revtex4-2}
\usepackage[T1]{fontenc}
\usepackage[utf8]{inputenc}
\usepackage{lmodern}
\usepackage{graphicx}
\usepackage{booktabs}
\usepackage{bm}
\usepackage{hyperref}
\usepackage{placeins}
\graphicspath{{figures/}}
\begin{document}
\title{Transient kinetic loading of a nanoscale cylinder by finite-thickness shocks}
\author{Zhikai You}
\affiliation{Institute of Nuclear and New Energy Technology, Tsinghua University, Beijing 100084, China}

\author{Jianan Zeng}
\affiliation{Division of Emerging Interdisciplinary Areas, Academy of Interdisciplinary Studies, The Hong Kong University of Science and Technology, Hong Kong SAR, China}

\author{Yiyang Zhang\thanks{Author to whom correspondence should be addressed: yiyangzhang@tsinghua.edu.cn}}

\affiliation{Institute of Nuclear and New Energy Technology, Tsinghua University, Beijing 100084, China}
\begin{abstract}
The classical impulsive picture of shock-particle loading relies on the assumption that the incident shock thickness is much smaller than the particle size. At nanometric scales, however, the physical shock thickness and the molecular mean free path can both become comparable to the particle dimension, driving the surface with a spatially distributed non-equilibrium state rather than a sharp jump. In this work, we investigate a planar shock crossing a fixed nanoscale cylinder in a rarefied diatomic gas using a deterministic discrete-velocity kinetic method. By systematically varying the upstream Knudsen number and shock Mach number, the incident shock thickness spans a wide range from sub-diameter to several times the cylinder diameter. The results show that, along the fixed-Mach sequences, broadening the incident front affects the maximum normalized load magnitude only slightly, but fundamentally alters the temporal evolution of the loading. As the shock broadens, the force peak progressively decouples from the incident pressure gradient, its lag increases from essentially zero to several shock-transit times, and the peak gradually loses its impulsive character to evolve into a broad plateau. Velocity-resolved diagnostics show that the evolving load is assembled over a broad molecular-velocity range rather than by one narrowly selected fast population. Signed surface momentum budgets connect the continuing force growth and subsequent decay to changes in the front, flank, and rear contributions. The ratio of shock thickness to body diameter (\(\delta/D\)) organizes the fixed-Mach progression, while a post-shock acoustic-time normalization brings the cross-Mach delays into an approximate common trend. Two additional exploratory cases reveal finite departures from that trend, limiting a thickness-only or universal linear interpretation. These results establish a kinetic picture of distributed transient loading: the load peak is set by how the finite-width transition is sampled in time, space, and molecular-velocity space, and this picture identifies the conditions under which classical impulsive and pressure-gradient closures cease to apply.

\end{abstract}
\maketitle

\section{Introduction}\label{sec:introduction}

The dynamics of shock--particle interactions is fundamental for numerous industrial applications and natural phenomena, such as volcanic eruptions and dust explosions.\cite{capecelatro2024review} Previous studies typically focus on the regime where the diameter of the particle \(D\) is much larger than the thickness of the shock \(\delta\), in which the shock is conventionally treated as an infinitely thin discontinuous front. Within this classical continuum limit, existing theoretical models provide a clear physical picture and accurately describe the load evolution during shock--particle contact.\cite{parmar2009model,behrendt2022force} However, recent advances in aerospace and semiconductor manufacturing have extended this problem to nanoscale particulate matter. Examples include rapid loading of nanoscale contaminants, the interaction between engine plumes and lunar regolith particles\cite{li2019plume}, and laser-induced shock cleaning of nanostructured surfaces\cite{zhou2006molecular}, all of which involve highly compressible flows interacting with isolated nanoscale particles. In these scenarios, the particle size becomes comparable to the shock thickness, and the physical picture of shock interaction with nanoscale particles remains incompletely understood.

At the macroscopic scale, shock--particle interactions can be described by the compressible Navier--Stokes equations. For instance, Behrendt et al.\cite{behrendt2022force} performed direct numerical simulations to investigate a planar shock sweeping over an isolated spherical particle at various Mach numbers and analyzed the load evolution. A key conclusion is that even though the flow properties change monotonically across the shock, the force on the particle varies non-monotonically and exhibits a pronounced peak. This behavior is associated with the reflection and diffraction of the shock over the particle surface, which is of significance for predicting the motion of dust under blast waves.\cite{sun2005drag} Furthermore, Parmar et al.\cite{parmar2009prediction,parmar2009model,parmar2012equation} established a loading model for a single particle induced by a shock, decomposing the force into quasi-steady, pressure-gradient, and history components. In this way, the force evolution and peak magnitude can be predicted from macroscopic pre- and post-shock parameters.\cite{ling2011unsteady} The physical premise of these classical models is that, in the continuum limit, the shock is treated as an infinitely thin discontinuity and the gas surrounding the particle is in local equilibrium.

In reality, a physical shock possesses a finite thickness, primarily determined by the molecular mean free path and the Mach number \(M_s\).\cite{alsmeyer1976density,boyd1993rotation} Here the density-based thickness is defined as \(\delta_{10-90}=|x_{0.9}-x_{0.1}|\), where \(\rho(x_\chi)=\rho_1+\chi(\rho_2-\rho_1)\). This measure differs from the maximum-gradient thickness \(\delta_\nabla=(\rho_2-\rho_1)/\max_x|\partial\rho/\partial x|\) commonly used in shock-structure studies.\cite{alsmeyer1976density,torrilhon2004shock} For monatomic-gas shock models, Torrilhon and Struchtrup\cite{torrilhon2004shock} describe a nonmonotonic maximum-gradient thickness that reaches a minimum of several upstream mean free paths at intermediate Mach numbers. For nitrogen, Boyd\cite{boyd1993rotation} shows that rotational relaxation and upstream temperature also affect the shock structure; the thickness in mean-free-path units therefore depends on the gas state, molecular model, and thickness definition. Meanwhile, molecules within the shock cannot relax to equilibrium in time, so their velocity distribution is typically strongly non-equilibrium.\cite{mottsmith1951shock} In mesoscopic-scale studies, such as those based on the direct simulation Monte Carlo (DSMC) method or the Burnett equations, the macroscopic parameter variations and the non-equilibrium evolution of the molecular velocity distribution function within the shock have been accurately characterized. However, in the aforementioned continuum-based models, the internal information of the shock is entirely screened off, and the influence of this non-equilibrium distribution on particle loading cannot be quantified.

When the particle size is comparable to the shock thickness (\(D \sim \delta \sim \lambda\)), the internal flow information of the shock becomes significant.\cite{lofthouse2007continuum} The non-equilibrium distribution of molecular velocities directly alters the molecular momentum flux at the wall. Zhou et al. used DSMC to study the loading on a single nanoscale particle adhered to a wall induced by a laser-induced shock wave. Similar to the large-particle case, this study also observed a non-monotonic variation of the load. Nevertheless, these studies are limited to macroscopic load statistics and have not yet explained the load variation laws from a molecular kinetic perspective. When the particle size and shock thickness are of the same order, it remains unclear whether the classical physical picture holds and whether the load prediction models within the traditional continuum framework are still applicable.

This study focuses on the applicability of classical load theory and the evolution of physical mechanisms when the physical shock thickness is comparable to the characteristic particle size. A fixed two-dimensional nanoscale cylinder is selected as a canonical configuration. This two-dimensional geometry exposes, in the cleanest manner, the load evolution as the front, flanks, and rear of the particle simultaneously sample the non-equilibrium wavefront. The core objective of this paper is to reveal how the macroscopic wall-force peak is reorganized in time, distributed in space, and assembled in molecular velocity space as a finite-width, highly non-equilibrium shock transition sweeps over the cylinder. To this end, we employ a deterministic discrete-velocity kinetic method to simulate a planar shock propagating over a fixed nanoscale cylinder in a rarefied diatomic gas. By systematically varying the upstream Knudsen number (which controls the shock thickness) and the shock Mach number, we construct a series of cases spanning shock thicknesses from sub-diameter to several times the cylinder diameter. The remainder of this paper is organized as follows. Section~II introduces the physical problem, the kinetic equations, the wall and boundary conditions, and the wall-force and molecular-flux diagnostics. Section~III presents the discretization sensitivity, the incident-shock consistency, and the numerical qualification of the high-Mach extension. Section~IV analyzes the flow morphology and higher-order transport, followed by the force-peak chronology and its spatial and molecular-velocity-space organization. The physical implications and scope are discussed alongside the results, and Section~V concludes the paper.

\section{Physical problem and formulation}\label{sec:problem}

\subsection{Shock and cylinder}\label{sec:problemA}

We consider a stationary circular cylinder of diameter $D=200\,\mathrm{nm}$ in a two-dimensional gas domain. The cylinder is infinite in the spanwise direction. Accordingly, $F'_x$ denotes force per unit span. A planar shock travels in the positive $x$ direction into gas initially at rest. Its Mach number relative to the upstream gas is $M_s$. The upstream temperature is $T_1=300\,\mathrm{K}$. The gas is represented by a nitrogen-like diatomic model with gas constant $R=296.8\,\mathrm{J\,kg^{-1}K^{-1}}$, ratio of specific heats $\gamma=1.4$, reference viscosity $\mu_1=1.76\times10^{-5}\,\mathrm{Pa\,s}$, and $\mu\propto T^{0.74}$.

The upstream Knudsen number is defined using the viscosity-based mean free path,

\begin{equation}\label{eq:kn}
\begin{aligned}
\mathrm{Kn}_1&=\frac{\lambda_1}{D},\\
\lambda_1&=\frac{\mu_1}{p_1}\sqrt{\frac{\pi R T_1}{2}}.
\end{aligned}
\end{equation}

We vary $\mathrm{Kn}_1$ by changing the upstream pressure $p_1$ at fixed $D$, $T_1$, and $\mu_1$. The scan therefore changes the post-shock Reynolds number together with the shock thickness relative to the cylinder.\cite{loth2008drag} The cases cover shock thicknesses that are sub-diameter, diameter-scale, and multi-diameter, and also include different Mach numbers.
The sampled parameter combinations include \(M_s=2,3,5,7\) and \(\mathrm{Kn}_1=0.03,0.08,0.15,0.30,0.50\); they do not form a full Cartesian parameter matrix.

\begin{figure}[tbp]
\centering\includegraphics[width=\columnwidth]{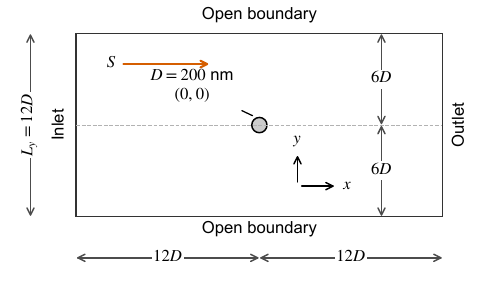}
\caption{Proposed $24D\times12D$ computational-domain geometry. A fixed cylinder of diameter $D$ is centered at $(0,0)$, and the incident shock travels in the positive $x$ direction. Distances from the center to the streamwise and transverse boundaries are $12D$ and $6D$, respectively; surface clearances are $11.5D$ and $5.5D$. Representative domain geometry; the case-dependent domain sizes ($10D\times6D$ to $28D\times16D$) are listed in Sec.~\ref{sec:problemA}, with the largest domains used for the broadest incident transitions.}\label{fig:domain}
\end{figure}

The cylinder is centered at the origin of a rectangular computational domain, with \(x\) and \(y\) denoting the streamwise and transverse coordinates, respectively. The domain extends over \(-L_x/2\leq x\leq L_x/2\) and \(-L_y/2\leq y\leq L_y/2\), excluding the solid region \(x^2+y^2<(D/2)^2\). The distances from the cylinder center to the streamwise and transverse boundaries are therefore \(L_x/2\) and \(L_y/2\), whereas the corresponding shortest clearances from its surface are \((L_x-D)/2\) and \((L_y-D)/2\). Domain sizes of \(10D\times6D\), \(14D\times8D\), \(20D\times12D\), and \(28D\times16D\) are used across the parameter study, with larger domains providing additional space for broader incident transitions and the subsequent loading history. Figure~\ref{fig:domain} illustrates the geometry and boundary labels using a proposed \(24D\times12D\) domain.

The cylinder surface is maintained at \(T_w=T_1\) and obeys fully diffuse reflection, with the density of the re-emitted distribution determined by zero net mass flux at each wall face. At the streamwise boundaries, incoming molecular velocities are assigned the appropriate upstream or downstream reservoir distributions. The upper and lower boundaries use free extrapolation. These boundaries represent the surrounding gas rather than confining solid walls.

The incident shock is prepared separately before the shock--cylinder calculation. We first evolve an unobstructed planar shock from a discontinuity connecting the equilibrium upstream and downstream states. This precursor calculation is continued until a mature, steadily propagating shock profile is obtained. The resulting molecular distribution functions are then spatially translated and mapped into the gas region of the cylinder domain, placing the shock upstream of the cylinder. The initialization transfers the full nonequilibrium shock structure, rather than reconstructing a local Maxwellian from its macroscopic moments. The subsequent calculation therefore follows the passage of an already developed finite-width shock over the cylinder, rather than the simultaneous formation of the shock and its interaction with the body. The initial shock position and domain extent are selected for each case to accommodate the incident profile and the required observation interval. The numerical resolution and preservation of the incident shock during propagation are examined in Sec.~\ref{sec:verification}.

The equilibrium states on the two sides of the initial discontinuity satisfy the Rankine--Hugoniot relations. For stationary upstream gas,

\begin{equation}\label{eq:rh}
\begin{aligned}
\frac{\rho_2}{\rho_1}&=\frac{(\gamma+1)M_s^2}{(\gamma-1)M_s^2+2},\\
\frac{p_2}{p_1}&=1+\frac{2\gamma}{\gamma+1}(M_s^2-1),\\
u_2&=S\left(1-\frac{\rho_1}{\rho_2}\right),
\end{aligned}
\end{equation}

where $S=M_s\sqrt{\gamma R T_1}$ is the shock speed. For $M_s=2$, $\rho_2/\rho_1=8/3$, $p_2/p_1=4.5$, $T_2/T_1=1.6875$, and $u_2=441.3\,\mathrm{m\,s^{-1}}$.

To connect the wall load to the spatial structure of the incident shock, it is necessary to know which part of the incident transition is sweeping over the front, center, and rear of the cylinder at different stages of the load evolution. For this purpose, we use a matched unobstructed control calculation, initialized from the same precursor profile but without the cylinder. It provides the undisturbed incident density profile and pressure field against which the cylinder response is compared. In this control calculation, we sample the density at \(x/D=-0.5\), \(0\), and \(0.5\), averaging over the transverse cells at each streamwise location. These sampling locations correspond to the geometric front, center, and rear of the cylinder in the absence of its flow disturbance. With the density progress defined as \(\chi=(\rho-\rho_1)/(\rho_2-\rho_1)\), linear interpolation in space and between saved times locates the crossings of \(\chi=0.1\), \(0.5\), and \(0.9\).

We set $t_0$ to the instant when the density midpoint of the unobstructed shock passes the cylinder center and use

\begin{equation}\label{eq:tau}
\tau=\frac{S(t-t_0)}{D}.
\end{equation}

One unit of $\tau$ is the time required for the shock to travel one cylinder diameter. This convention aligns cases with different shock speeds without assigning a single arrival time to a finite-thickness wave.

\subsection{Kinetic description and unsteady GSIS}

For the nanoscale gas flows considered in this study, the molecular mean free path is comparable to the cylinder diameter. At this mesoscopic scale, the gas behavior departs from the continuum assumption (i.e., the Navier--Stokes equations). Instead, the spatiotemporal evolution of the molecular velocity distribution function must be described from the kinetic theory, governed by the Boltzmann equation. For a diatomic gas with translational and rotational degrees of freedom, we employ the kinetic equation:

\begin{equation}\label{eq:kinetic}
\partial_t f_k+\boldsymbol{\xi}\cdot\nabla_{\boldsymbol{x}} f_k
=\mathcal{C}_k(\boldsymbol{f}),\qquad k=0,1,2,
\end{equation}

where \(\bm{\xi} = (\xi_x, \xi_y)\) is the molecular velocity and \(f_k\) are the reduced velocity distribution functions. The collision term \(\mathcal{C}_k\) on the right-hand side adopts the Rykov relaxation model.\cite{rykov1975model,zeng2023polyatomic} Compared to the classical BGK model,\cite{bgk1954model} the Rykov model introduces independent translational and rotational relaxation times, which correctly recovers the Prandtl number and bulk viscosity effects of diatomic gases. This is crucial for the present problem: as the finite-width shock sweeps over the cylinder, intense translational-rotational energy exchange occurs both within the shock internal structure and in the near-wall region.The adopted relaxation model supplies the kinetic stress and heat flux used throughout; Sec. III.B quantifies its incident-shock structure against reference DSMC data.

To efficiently solve this equation, we employ the unsteady general synthetic iterative scheme (GSIS). Since pure kinetic iterations can converge slowly in the near-continuum regime (where the mean free path is much smaller than the macroscopic gradient length), the core idea of GSIS is to introduce macroscopic synthetic equations as a preconditioner.\cite{su2020convergence,zhu2021nonlinear} In this framework, the solver advances the molecular distribution function, which supplies the kinetic stress and heat flux, while the synthetic equations communicate long-wavelength changes through the macroscopic fields. The GSIS framework adopted here follows its established construction for polyatomic and unsteady rarefied-gas flows~\cite{zeng2023unsteady,zeng2023polyatomic}.

Mathematically, the macroscopic synthetic equations consist of the mass, momentum, total-energy, and rotational-energy balances. The first three are
\begin{equation}
\begin{aligned}
    \frac{\partial \rho}{\partial t} + \frac{\partial (\rho u_i)}{\partial x_i} &= 0, \\
    \frac{\partial (\rho u_i)}{\partial t} + \frac{\partial (\rho u_i u_j + p \delta_{ij} + \sigma_{ij})}{\partial x_j} &= 0, \\
    \frac{\partial E}{\partial t} + \frac{\partial}{\partial x_i} \left[ (E + p) u_i + u_j \sigma_{ij} + q_i \right] &= 0,
\end{aligned}
\end{equation}
where \(p=\rho RT_{\mathrm{tr}}\) is the translational pressure and \(E\) is the total energy, including rotation. Rotational energy has its own transport balance and collisional exchange source. In the implementation, stress and heat flux are not advanced by independent moment-evolution equations. Instead, their synthetic constitutive fluxes are written as
\begin{equation}\label{eq:hot}
\begin{aligned}
\sigma_{ij}&=\sigma_{ij}^{\mathrm{NSF}}+\Pi^H_{ij},&
\Pi^H_{ij}&=\sigma_{ij}^{\mathrm{kin}}-\sigma_{ij}^{\mathrm{NSF}},\\
q_i&=q_i^{\mathrm{NSF}}+q_i^H,&q_i^H&=q_i^{\mathrm{kin}}-q_i^{\mathrm{NSF}}.
\end{aligned}
\end{equation}
Here \(\sigma_{ij}^{\mathrm{NSF}}=-\mu(\partial_j u_i+\partial_i u_j-\tfrac23\delta_{ij}\nabla\cdot\boldsymbol u)\), and the conductive heat flux includes translational and rotational contributions with the model's respective conductivities. The factor \(2/3\) retains three translational degrees of freedom although spatial variation is two-dimensional. The corrections are evaluated from the current kinetic state. Within each physical time step, GSIS alternates kinetic and synthetic updates until the complete kinetic residual converges; it does not replace the physical transient by a steady solution. Synthetic updates are retained only when they decrease that residual and preserve an admissible state. The \(\mathrm{Kn}_1=0.03\) cylinder cases use GSIS, whereas the other cases use direct kinetic iteration because of the synthetic solve's extra cost. Both solve the same discrete kinetic equations. HoT remains a well-defined diagnostic in either mode.

To accurately simulate the interaction between the finite-width shock and the cylinder, we first develop a mature planar shock from the Rankine--Hugoniot discontinuity in an unobstructed computational domain (the precursor). This precursor uses a uniform grid with spacing \(\Delta x/\lambda_1=0.25\) and is advanced until the internal shock structure is fully established. The full non-equilibrium velocity distribution of this precursor is then translated into the actual computational domain containing the cylinder as the initial condition. Additionally, a matched unobstructed control case is run; it retains the same grid spacing through the interaction region while stretching in the far field, providing the incident shock speed and the undisturbed pressure field.

For the numerical discretization, physical time is advanced using the backward Euler scheme with a uniform time step of \(\Delta t\sqrt{RT_1}/\lambda_1=0.125\), and the spatial flux is approximated by a first-order upwind scheme. In velocity space, six cases use a \(32\times32\) velocity grid over \([-10,10]^2\) in units of \(\sqrt{RT_1}\). The broader distribution for the \(M_s=3\), \(\mathrm{Kn}_1=0.30\) case is represented by \(40\times40\) points over \([-12,12]^2\). To ensure solution reliability, the iteration within each physical time step continues until the complete kinetic residual falls below \(10^{-6}\). Mass balance, wall impermeability, distribution positivity, and velocity-integrated force closure are simultaneously enforced as complementary constraints.

The cylinder is fixed at \(T_w=T_1\). Molecules leaving its surface obey fully diffuse reflection, with the re-emitted density set by zero net mass flux on each wall face. The transverse boundaries use free extrapolation, and the streamwise boundaries admit the appropriate upstream or downstream reservoir distributions for incoming velocities. Additionally, the matched unobstructed control case provides the incident shock speed, its \(10\%--90\%\) density thickness \(\delta_{10-90}\), and the local undisturbed pressure field \(p_\infty(x,t)\).

\subsection{Wall-force and molecular-flux diagnostics}

The instantaneous streamwise force is obtained from the velocity distribution at each wall face:

\begin{equation}\label{eq:force}
\begin{aligned}
F'_x(t)&=\int_{\partial C}\mathcal{P}_x(\boldsymbol{x},t)\,ds,\\
\mathcal{P}_x&=\int\xi_x(\boldsymbol{\xi}\cdot\boldsymbol{n}_g)
f_w\,d\boldsymbol{\xi}.
\end{aligned}
\end{equation}

where $f_w$ is the mass distribution and $\boldsymbol{n}_g$ points out of the gas domain and into the solid. The sign convention therefore yields the force on the cylinder. In the reduced-distribution implementation, the corresponding discrete momentum moment is evaluated with the same wall trace and velocity quadrature as the flow solver. We normalize it by the post-shock dynamic pressure and projected cylinder width,

\begin{equation}\label{eq:cd}
C_D(t)=\frac{F'_x(t)}{\frac{1}{2}\rho_2 u_2^2 D}.
\end{equation}

With $q_2=\rho_2u_2^2/2$, this normalization places the instantaneous kinetic force on the post-shock dynamic-pressure scale. The traction on each wall segment is decomposed along its local normal and tangent, giving $C_D=C_D^{(n)}+C_D^{(t)}$. We also partition the wall into front, rear, upper, and lower sectors. At selected times, each sector's force is resolved by incoming or emitted molecules and by discrete $\xi_x,\xi_y$ bins, linking the integrated load directly to the molecular populations that construct it.

For comparison with a conventional undisturbed-flow picture, we define a pressure-gradient proxy,
\begin{equation}\label{eq:grad}
C_{\nabla p}^{\mathrm{proxy}}(\tau)
=-\frac{\pi D}{2\rho_2 u_2^2}(\partial_xp_\infty)_{x=0}.
\end{equation}
Here, the displaced area of a two-dimensional cylinder is \(\pi D^2/4\), so the pressure-gradient force acting on it is \(-(\pi D^2/4)\partial_x p_\infty\). Normalizing this force by the characteristic force \(q_2 D\) (i.e., \(\frac{1}{2}\rho_2 u_2^2 D\)) yields the expression above. The gradient is evaluated on the locally refined matched-control mesh and interpolated to \(x=0\). Equation~(\ref{eq:grad}) provides an incident-flow clock against which the kinetic wall response can be measured.

\section{Numerical verification}\label{sec:verification}

Before diving into the physical discussion of the loading mechanisms, we first conduct numerical verifications to ensure that the revealed physics is not contaminated by spatial discretization errors, and to confirm that the kinetic solver accurately captures the underlying shock non-equilibrium structure of the shock.

\subsection{Grid convergence and boundary conditions}

Spatial convergence was assessed for every Mach--Knudsen combination considered in this study using three successively refined meshes. Refinement covered the incident-shock propagation region, the cylinder surface, and the near wake. For each case, the computational domain, physical time step, velocity quadrature, and iterative tolerance were held fixed, and the same mature precursor solution was mapped onto each mesh. The assessment included the incident density thickness, the complete drag history, the peak drag coefficient, the force--gradient lag, and the post-peak retention \(R_1\).

As an example, for the \(M_s=2,\ \mathrm{Kn}_1=0.15\) case, the characteristic cell sizes in the refined region were \(h/h_f=2.0,\ 1.5,\) and \(1.0\), where \(h_f\) denotes the finest-grid spacing. The three meshes yielded peak drag coefficients of \(3.321\), \(3.288\), and \(3.276\), respectively, while the corresponding force--gradient lags were \(\Delta\tau=0.752,\ 0.726,\) and \(0.716\). The retention \(R_1\) increased from \(0.921\) to \(0.927\) and \(0.929\), and the incident thickness approached \(\delta_{10-90}/D=1.250\), compared with \(1.280\) and \(1.259\) on the two coarser meshes. Between the medium and fine meshes, the peak coefficient changed by \(0.37\%\), the lag by \(0.010\) in shock-transit units, and the retention by \(0.002\); the corresponding thickness change was \(0.72\%\).

Across the full parameter set, the medium- and fine-grid solutions showed consistent convergence. The maximum change in the peak drag coefficient was \(0.9\%\), and the largest difference between the drag histories, normalized by the corresponding fine-grid peak coefficient, was \(1.5\%\). The force--gradient lag changed by at most \(0.03\) in shock-transit units, while the maximum absolute change in \(R_1\) was \(0.004\). The incident density thickness differed by no more than \(1.2\%\). These bounds were evaluated over all cases, rather than inferred from a single representative calculation. Refinement preserved the observed ordering of load timing and post-peak retention along the fixed-Mach sequences. The finest mesh for each case was adopted for the results reported below.

\subsection{Physical consistency and self-similarity of the incident shock}

When the shock thickness is comparable to the particle size, the non-equilibrium structure within the incident shock directly dictates the evolution of the wall load. Therefore, prior to introducing the cylinder, we must strictly verify the physical consistency of the unobstructed shock during free propagation. 

To verify this, we tracked the self-similar evolution of a planar shock in the domain without the cylinder. We quantify its scale using the \(10\%--90\%\) density thickness \(\delta_{10-90}\) and non-dimensionalize the distance by the upstream mean free path \(\lambda_1\). Table~\ref{tab:shock_consistency} lists the dimensionless shock thickness \(\delta_{10-90}/\lambda_1\), the maximum relative differences in the normalized density, velocity, and temperature profiles, and the relative error in the shock propagation speed compared to the Rankine--Hugoniot theoretical value for the original nine-case set. The results show that for a given Mach number, \(\delta_{10-90}/\lambda_1\) remains nearly constant across different Knudsen numbers (from \(\mathrm{Kn}_1 = 0.03\) to \(0.50\)), exhibiting close numerical self-similarity. For example, at \(M_s=2\), this value stabilizes at approximately \(8.34\). Furthermore, the profiles of density, velocity, translational temperature, and rotational temperature within the shock highly collapse after non-dimensionalization, with all maximum relative differences remaining below \(0.41\%\), and the shock propagation speed agrees well with the Rankine--Hugoniot prediction.

\begin{table}[h]
\centering
\caption{Self-similarity and consistency of the unobstructed incident shock.}
\label{tab:shock_consistency}
\begin{tabular}{lcccc}
\hline\hline
 & \(M_s=2\) & \(M_s=3\) & \(M_s=5\) & \(M_s=7\) \\
\hline
\(\mathrm{Kn}_1\) range & 0.03--0.50 & 0.03--0.30 & 0.15 & 0.15 \\
\(\delta_{10-90}/\lambda_1\) & 8.34 & 7.39 & 8.70 & 10.57 \\
Max. profile diff. & \(<0.41\%\) & \(<0.41\%\) & \(<0.10\%\) & \(<0.07\%\) \\
Speed error & \(<0.015\%\) & \(<0.015\%\) & \(<0.004\%\) & \(<0.004\%\) \\
\hline\hline
\end{tabular}
\end{table}

\begin{figure}[tbp]
\centering\includegraphics[width=\columnwidth]{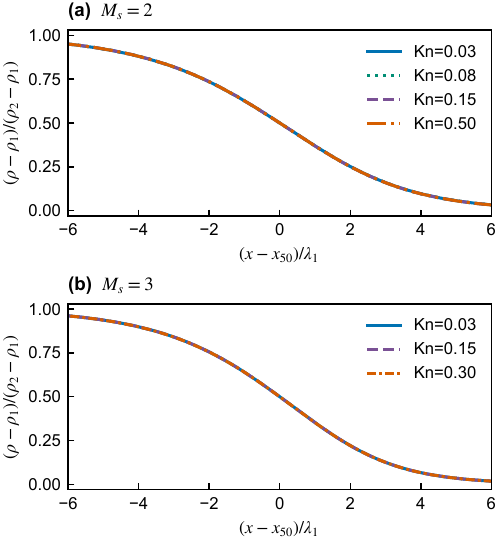}
\caption{Incident-density consistency in obstacle-free control domains near centre arrival. Profiles are aligned by their density midpoint $x_{50}$ and scaled by $\lambda_1$; density is normalized by its equilibrium jump. Comparison is within each Mach number, not between shocks of different strength.}\label{fig:shockcheck}
\end{figure}

This verification establishes preservation of the scaled incident structure at the adopted numerical resolution (Fig.~\ref{fig:shockcheck}). For fixed Mach number and molecular model, the thickness scales with \(\lambda_1\); its coefficient also depends on shock strength and the thickness definition. These tests provide a data foundation for scanning \(\delta/D\) by varying \(\mathrm{Kn}_1\), but do not constitute mathematical proof of discretization independence or independent validation of the collision model.
Table~\ref{tab:shock_consistency} summarizes the original nine-case set. The two added $M_s=5$ tests at $\mathrm{Kn}_1=0.08$ and 0.30 give $\delta_{10-90}/\lambda_1=8.698$ and 8.696, respectively, and pass their precursor--control profile gates. Across the seven core cylinder cases, the maximum complete kinetic residual is below $10^{-6}$, the relative mass defect below $3.70\times10^{-5}$, the absolute wall mass flux below $1.49\times10^{-13}$ in solver units, and the integrated negative fraction below $4.09\times10^{-6}$.

Following these verification and qualification results, Table~\ref{tab:cases} collects the seven core cases and four exploratory high-Mach cases, together with the measured incident density thickness relative to the cylinder diameter. The tabulated thickness ratios characterize the incident profiles at the adopted resolution, subject to the numerical limitations discussed above.
\begin{table}[htbp]
\caption{Sampled parameter combinations and incident density thickness
$\delta_{10\text{--}90}/D$. Entries are $\delta_{10\text{--}90}/D$ at each
$\mathrm{Kn}_1$; dashes denote unsampled combinations.}
\label{tab:cases}
\centering
\begin{tabular}{c c c c c c}
\toprule
$M_s$ & $\mathrm{Kn}_1=0.03$ & $0.08$ & $0.15$ & $0.30$ & $0.50$ \\
\midrule
2 & 0.246 & 0.668 & 1.250 & --  & 4.170 \\
\addlinespace
3 & 0.222 & --    & 1.109 & 2.221 & --   \\
\addlinespace
5 & --    & 0.696 & 1.305 & 2.609 & --   \\
\addlinespace
7 & --    & --    & 1.586 & --   & --   \\
\bottomrule
\end{tabular}
\end{table}

\section{Results}\label{sec:results}
\begin{figure*}[t]
\centering\includegraphics[width=.94\textwidth]{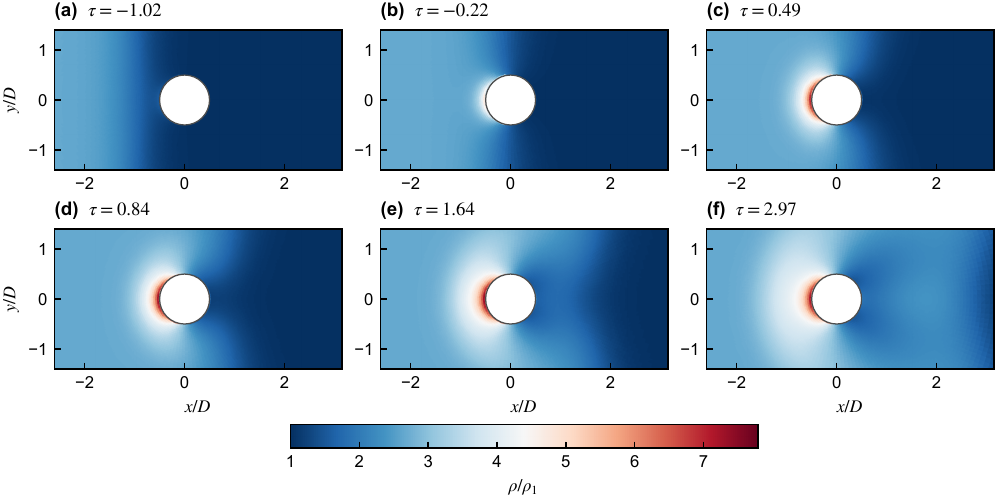}
\caption{Density evolution during passage of a body-scale incident front at $M_s=2$, $\mathrm{Kn}_1=0.15$. Panels are native saved states at the indicated $\tau$; positions are scaled by $D$ and density by $\rho_1$. The sequence shows incident passage and cylinder-induced compression;the overlap of the two regions grows with $\delta/D$.}\label{fig:density}
\end{figure*}

\subsection{Flow morphology and nonequilibrium transport}

Relative to the cylinder, the incident family spans \(\delta_{10-90}/D = 0.246, 0.668, 1.250,\) and \(4.170\) at \(M_s = 2\) and \(0.222, 1.109,\) and \(2.221\) at \(M_s = 3\) (Table~\ref{tab:cases}). It therefore crosses the ordering central to the problem: the shock changes from a thin incident layer to a transition that envelops the body. Figure~\ref{fig:density} illustrates the intermediate passage, for which the shock width and diameter of the cylinder are comparable.

The density sequence first shows the passage of the undisturbed transition and then the development of a curved compression adjacent to the windward surface. Gas compression is concentrated ahead of the cylinder while the flanks and rear remain embedded in a spatially varying incident state. For this body-scale front, the incident transition and the body-induced compression occupy overlapping regions, and their overlap grows with $\delta/D$; The sequence thus connects the incident structure to the evolving fore-aft flow asymmetry.

The relevant contrast with a large body in a continuum gas is the separation of scales. When both $\delta/D\ll1$ and $\lambda_1/D\ll1$, the incident front is sharp on the body scale, and the interaction can be described through reflection at the windward surface and diffraction around the body. A distinct reflected front has, for example, been resolved experimentally and numerically for continuum flow past a circular cylinder.\cite{glazer2011reflection} This does not imply an instantaneous surface response: even a sharp incident front produces a time-dependent redistribution of pressure as the disturbance travels around the body. The present interaction retains this geometric obstruction, but the incident transition itself occupies an appreciable part of the region in which the body-induced compression develops.

\begin{figure*}[t]
\centering\includegraphics[width=6.69in]{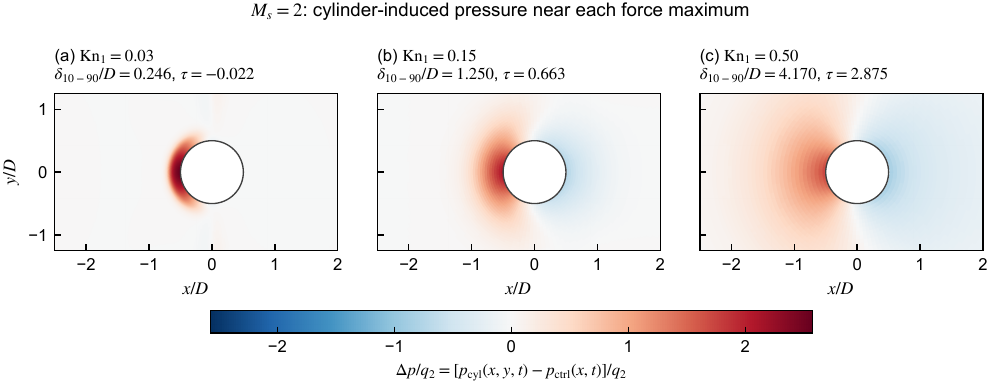}
\caption{Cylinder-induced pressure disturbance at $M_s=2$ near each case's force maximum. Panels (a--c) show $\mathrm{Kn}_1=0.03$, 0.15, and 0.50 at native times $\tau=-0.022$, 0.663, and 2.875, respectively. The plotted quantity is $\Delta p/q_2=[p_{\mathrm{cyl}}(x,y,t)-p_{\mathrm{ctrl}}(x,t)]/q_2$, where $p$ is the translational scalar pressure and $q_2=\rho_2u_2^2/2$. Each cylinder snapshot is paired with a control snapshot at the same physical time; only spatial interpolation of the planar control profile is used. Native cylinder cells share a symmetric color scale covering all displayed extrema. Positive and negative values indicate pressure above and below the unobstructed reference, respectively.}\label{fig:pressure}
\end{figure*}

To distinguish body-induced compression from the incident pressure rise, we subtract the matched unobstructed pressure field from the cylinder field at the same physical time, defining \(\Delta p(x,y,t)=p_{\mathrm{cyl}}(x,y,t)-p_{\mathrm{ctrl}}(x,t)\). The planar control pressure is transversely averaged and linearly interpolated to the cylinder-cell streamwise positions. Figure~\ref{fig:pressure} compares native snapshots near the respective force maxima for \(M_s=2\), using a common color scale for \(\Delta p/q_2\). The \(\mathrm{Kn}_1=0.03\) case produces a compact positive-pressure anomaly ahead of the cylinder. At \(\mathrm{Kn}_1=0.15\) and 0.50, this anomaly extends farther upstream and around the flanks, while a broader pressure deficit develops behind the cylinder. Across the displayed cells, the maximum positive anomaly decreases from 2.574 to 2.073 and 1.693 in units of \(q_2\). Thus the peak-stage disturbance becomes less concentrated even as it occupies a larger surrounding region. To characterize its concentration over a fixed upstream window, we define
\begin{equation}
I_c = \frac{\langle \Delta p \rangle_{\Omega_+}}{P_{99,\Omega_+}(\Delta p)},
\end{equation}
where \(\Omega_+\) contains cell centers satisfying \(-2.5<x/D<-0.53\), \(|y/D|<0.75\), and \(\Delta p>0\). The mean and 99th percentile are evaluated over these positive cell samples with equal weights, consistent with the archived diagnostic. The resulting \(I_c\) values are 0.107, 0.263, and 0.438 for \(\mathrm{Kn}_1=0.03\), 0.15, and 0.50, respectively. This cell-sampling indicator describes concentration within the stated window, rather than an area-weighted extent or a reflected-shock thickness. The field comparison concerns each case's load-peak stage, not a common \(\tau\); it shows a spatially more distributed disturbance along the coupled Knudsen--thickness sequence.

\begin{figure*}[t]
\centering\includegraphics[width=.94\textwidth]{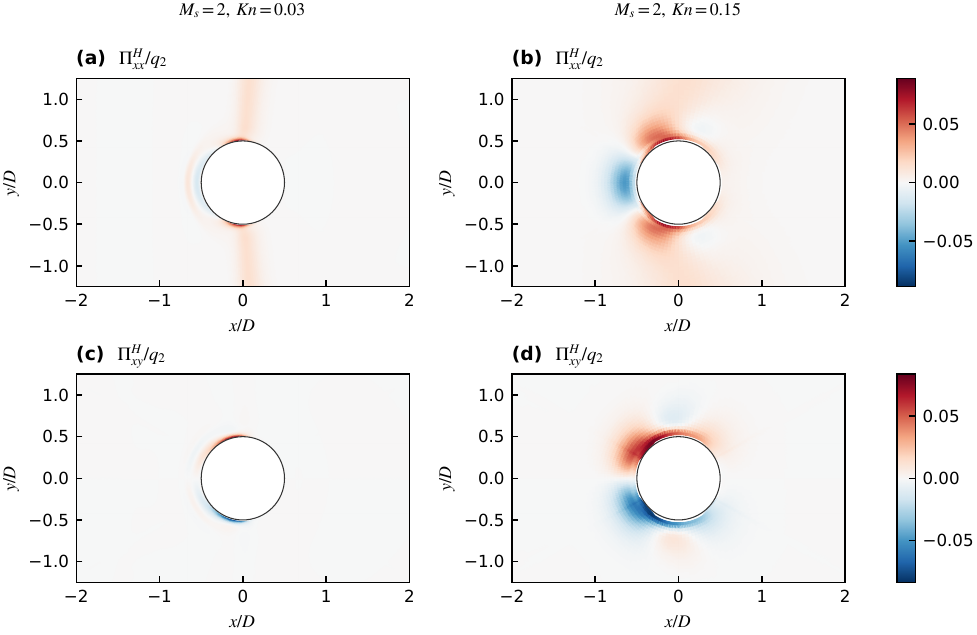}
\caption{Higher-order stress fields at $M_s=2$ near matched-control shock-centre arrival. Left: $\mathrm{Kn}_1=0.03$, $\delta_{10-90}/D=0.246$; right: $\mathrm{Kn}_1=0.15$, $\delta_{10-90}/D=1.250$. Panels (a,b) show $\Pi^H_{xx}/q_2$ and (c,d) show $\Pi^H_{xy}/q_2$, with $\Pi^H=\sigma^{\mathrm{kin}}-\sigma^{\mathrm{NSF}}$. Native snapshots have $\tau=0.00424$ and $-0.00299$, respectively; no temporal field interpolation is used. Each component shares a symmetric color scale covering all displayed extrema. These are cell-centred constitutive differences, not separate wall-force contributions.}\label{fig:hot}
\end{figure*}

These observations suggest a progression from localized interception of the incident layer to compression embedded within a body-spanning transition. The incident rise time at a fixed point is of order $\delta/S$, whereas passage across the cylinder takes $D/S$; their ratio is $\delta/D$. For a sub-diameter front, a surface location passes through the incident rise over a small fraction of the body-crossing time. When $\delta/D$ is of order unity, changes in the incident state persist while compression and flow deflection develop around the cylinder. For $\delta/D\gg1$, much of the body can lie inside the transition simultaneously, with smaller undisturbed state differences across one diameter relative to the full shock jump. The broader pressure anomaly is consistent with this distributed interaction. We therefore characterize the compression by its spatial extent and overlap, quantified below through $\Pi^H$ fields and the matched-control pressure anomaly.

Figure~\ref{fig:hot} compares the higher-order stress fields at fixed \(M_s=2\) for \(\mathrm{Kn}_1=0.03\) and 0.15, near the passage of the incident shock midpoint through the cylinder center (\(\tau\approx0\)). The corresponding incident thickness ratios are \(\delta_{10-90}/D=0.246\) and 1.250, spanning a sub-diameter front and a body-scale transition. The four panels show the streamwise normal-stress correction \(\Pi^H_{xx}\) and shear-stress correction \(\Pi^H_{xy}\), each normalized by \(q_2\). These quantities measure departures from the local first-order viscous constitutive relation, rather than the total normal and shear stresses.\cite{zhu2021nonlinear,zeng2023polyatomic}

For the thinner front, the pronounced near-wall corrections are confined to narrow regions around the cylinder. For the thicker front, the signed structures extend farther into the surrounding gas: the negative normal-stress correction ahead of the windward face is accompanied by positive regions near the flanks, while the shear-stress correction has opposite signs above and below the centerline. This shows that the change in shock thickness alters the spatial organization and extent of directional nonequilibrium momentum transport, rather than merely the morphology of the density front. The opposite shear signs are consistent with the upper--lower symmetry of the flow, whereas the normal-stress pattern distinguishes the windward compression from the lateral deflection regions. These structures exhibit a clear spatial organization, reflecting a systematic departure from the local first-order closure.

At the molecular level, increasing $\lambda_1/D$ allows molecules to sample more spatially separated gas states between collisions, while wall-emitted molecules contribute a population set by the diffuse boundary condition. Their evolving mixture need not have the stress predicted from the local velocity gradient alone. This gives a kinetic interpretation of the extended HoT structures: momentum transport reflects spatial sampling and relaxation as well as local deformation. The maps include both the incident shock's intrinsic nonequilibrium and its modification by the cylinder; they do not separate those populations. Moreover, momentum balance involves the divergence of the stress, so a large HoT value is not by itself a measure of its contribution to the integrated wall force.

The HoT field reveals the spatial extent of nonequilibrium momentum transport. For the thin front, the significant HoT region is confined to the near-wall layer. As \(\delta/D\) increases, the HoT structures extend upstream into the incident layer and toward the flanks and rear, with a spatial scale comparable to the incident shock thickness. In the classical large-particle picture, nonequilibrium corrections are concentrated near the wall and in the reflection/diffraction region, remaining spatially separable from the incident layer. Here, however, the HoT field overlaps with both the body-induced compression and the incident transition, indicating a loss of scale separation. Together with the density and control-subtracted pressure fields, this confirms that the interaction transitions from a relatively localized process to a spatially distributed one. Because the local field variables alone are insufficient to quantify the evolution of the integrated force, the macroscopic load timing must be resolved directly from the spatiotemporal accumulation of the wall momentum flux.

\begin{figure*}[t]
\centering
\includegraphics[width=0.94\textwidth]{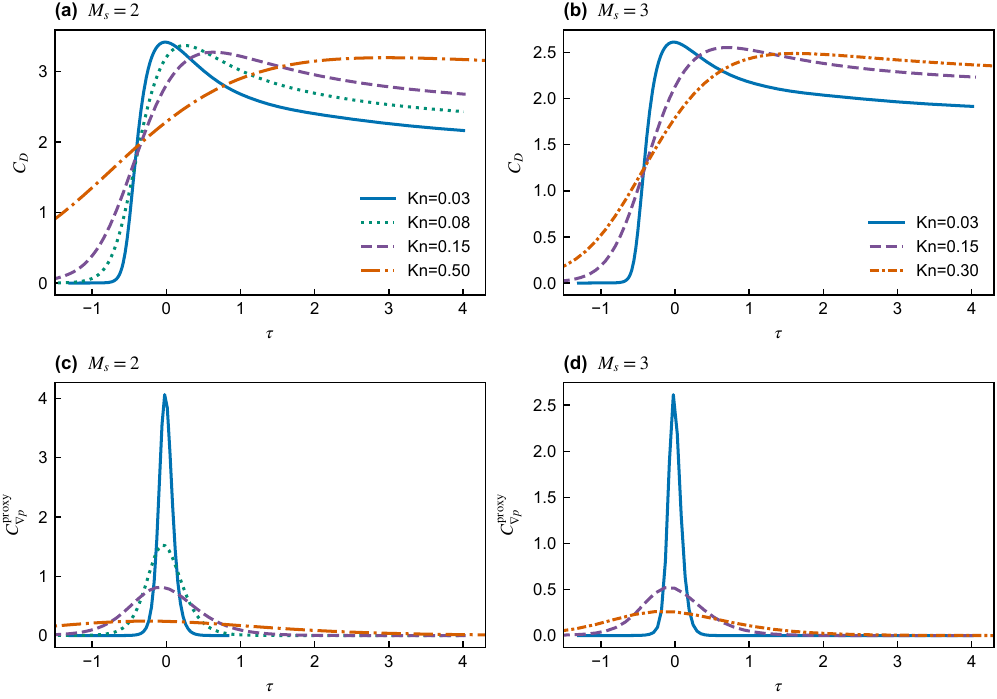}
\caption{Wall-force chronology. (a,b) Drag coefficient for $M_s=2,3$; (c,d) the corresponding matched-control pressure-gradient proxy. Each panel contains only the indicated Knudsen cases, with the same color and line style in its force and proxy panels. The common displayed interval is $-1.5\leq\tau\leq4.3$; no extrapolation is added.\label{fig:wall}}
\end{figure*}
\begin{figure*}[t]
\centering\includegraphics[width=6.69in]{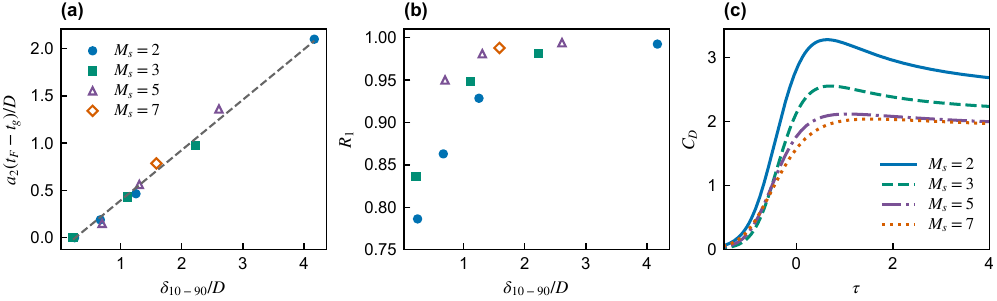}
\caption{Timing, persistence, and load evolution across the sampled parameter paths. (a) Force--gradient lag normalized by $D/a_2$, with the nine-case frozen fit; the additional $M_s=5$, $\mathrm{Kn}_1=0.08$ and 0.30 points are not used to refit it. (b) Retention $R_1$ one shock-transit time after the peak, with its original definition unchanged. (c) Drag-coefficient histories at fixed $\mathrm{Kn}_1=0.15$ for $M_s=2,3,5,7$. Here $C_D=F'_x/(\rho_2u_2^2D/2)$ uses each case's post-shock dynamic pressure, without further normalization by the force maximum; $\tau$ retains the matched-control centre-arrival reference, without peak alignment. The same symbol and color denote the same Mach number in (a,b); open symbols identify exploratory high-Mach cases. The $M_s=5,7$ histories in (c) are also exploratory. Points are shown without error bars for clarity; native time-localization brackets for the additional $M_s=5$ cases are given in the text below. Curves show recorded values within the displayed interval, not steady-state extrapolations.}\label{fig:scaling}
\end{figure*}
\subsection{From synchronous to delayed loading}\label{sec:peak}

Having examined the spatial morphology and non-equilibrium transport structures of the flow field, we next examine how these kinetic transport processes govern the macroscopic force evolution on the cylinder. Figures~\ref{fig:wall}(a) and \ref{fig:wall}(b) show the evolution of the total drag coefficient with dimensionless time \(\tau\) for different dimensionless shock thicknesses at \(M_s=2\) and \(M_s=3\). The finite-width shock fundamentally alters the morphology of the load evolution. For a thin shock (e.g., \(\delta_{10-90}/D=0.246\)), the shock thickness remains smaller than the particle size, consistent with the classical continuum limit; the load manifests as a sharp pulse that rises to its peak and decays rapidly. As the shock broadens, the load profile stretches temporally, the peak flattens, and the loading persists for a longer duration.

To quantify this macroscopic evolution, we extract two key characteristics: the arrival time of the force peak and its magnitude. Intuitively, a broader shock leads to a significant delay in the force peak, while its peak magnitude does not change drastically. To understand this "temporal reorganization" in depth, we use the pressure-gradient proxy in Eq.~\eqref{eq:grad} as an incident-wave clock undisturbed by the cylinder. It represents the equivalent pressure-gradient force on the displaced cylinder area \(\pi D^2/4\) in the classical continuum picture.

By comparing with this incident clock, we can clearly quantify the delay of the force peak. Since the maximum of the undisturbed incident pressure gradient consistently remains close to the passage of the shock center, the force-gradient lag grows from essentially zero (0.001) to 0.291, 0.716, and 3.230. Even in the sub-diameter case (\(\delta_{10-90}/D = 0.668\)), a finite lag is already present, indicating that the wall response begins to separate from the incident-gradient clock before the front fully spans the body. For the three broader fronts, the lag reaches 0.44, 0.57, and 0.77 shock crossing times \(\delta/S\), demonstrating that the force peak follows progressively later stages within the incident transition.

This temporal delay is directly accompanied by the disappearance of the peak's impulsive character. The peak excess relative to the finite-time reference, \(C_{D,\max}/C_D(4) - 1\), falls from 57.9\% for the thin front to 0.8\% for the widest front. This means that broadening the incident front does not simply suppress the normalized maximum amplitude (which decreases only slightly from 3.418 to 3.197 at \(M_s=2\)), but fundamentally alters the distribution of the load along the time axis: under thin fronts, the wall experiences an abrupt force rise followed by significant flow relaxation; in the body-spanning limit, the loading evolves into a broad plateau-like response. Because \(C_D(4)\) samples different elapsed times after the maximum, an equal-post-peak comparison is introduced in the subsequent section to further examine this broadening effect.Here, \(C_D(4)\) serves as a finite-time shape reference, so the quoted excess measures the sharpness of the transient peak rather than a steady-state overshoot.

To further quantify the decay rate of the load after the peak, we define the force retention over one shock-transit time after the peak:
\begin{equation}\label{eq:R1}
R_{1} = \frac{C_{D}(\tau_{F,\max} + 1)}{\hat{C}_{D,\max}},
\end{equation}
where \(\hat{C}_{D,\max}\) is the directly sampled maximum, and \(\tau_{F,\max}\) is the peak time. The numerator evaluates the force coefficient at \(1 \tau\) (i.e., one cylinder shock-transit time) after the peak. At \(M_s=2\), \(R_1\) rises from 0.786 through 0.863 and 0.929 to 0.992; at \(M_s=3\), it increases from 0.836 to 0.948 and 0.981. This indicates that, within a fixed-Mach sequence, a thicker shock leads to a stronger retention of the force after the peak, and the "plateau" feature of the loading becomes more pronounced.

More importantly, this broad-peak characteristic holds even when the Mach number varies. The comparison at a fixed Knudsen number (\(\mathrm{Kn}_1=0.15\)) for \(M_s=2, 3, 5, 7\) shows that, although the actual shock thickness does not increase monotonically (\(\delta_{10-90}/\lambda_1\) is 8.336, 7.393, 8.698, and 10.574, respectively), the force-peak time \(\tau_F\) is monotonically delayed (0.638, 0.705, 1.067, and 1.567), and the retention \(R_1\) keeps rising (0.929, 0.948, 0.981, and 0.988). These shock-transit-time measures are therefore not solely determined by shock thickness. A higher Mach number changes the incident molecular state and post-shock thermodynamics, but also shortens the dimensional interval represented by one unit of \(\tau\). The apparent increase in persistence must consequently be considered together with the choice of response clock.

\begin{figure*}[t]
\centering\includegraphics[width=6.69in]{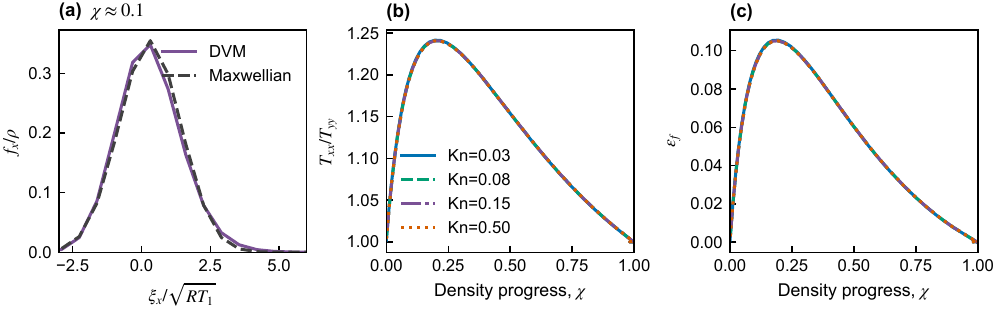}
\caption{Velocity-space structure inside unobstructed $M_s=2$ shocks. (a) Streamwise marginal and matched local Maxwellian at the sample closest to $\chi=0.1$ for $\mathrm{Kn}_1=0.15$. (b) Translational anisotropy $T_{xx}/T_{yy}$ and (c) normalized distribution departure $\epsilon_f=\rho^{-1}\int|f-f_M|\,\mathrm{d}\boldsymbol{\xi}$ versus density progress for four Knudsen numbers. The Maxwellian matches density, mean velocity and the mean in-plane translational variance of the reduced mass distribution. The diagnostics characterize the incident shock prior to its interaction with the cylinder.}\label{fig:incident}
\end{figure*}
\begin{figure*}[t]
\centering\includegraphics[width=.96\textwidth]{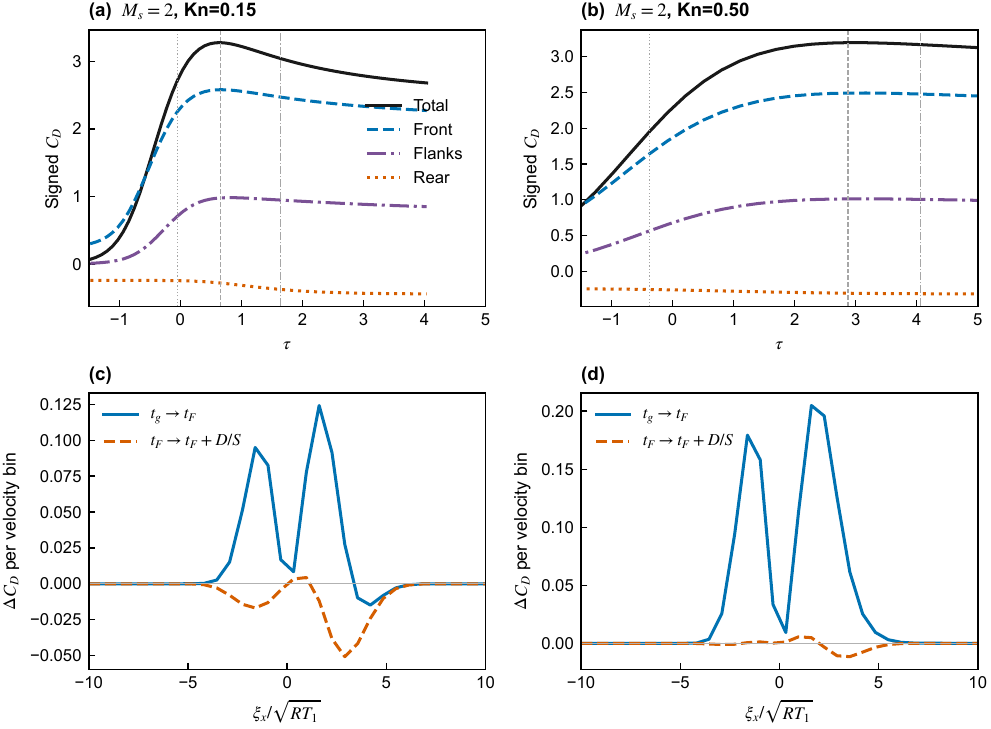}
\caption{Signed kinetic assembly and decay of wall force at $M_s=2$. Columns correspond to $\mathrm{Kn}_1=0.15$ and 0.50. (a,b) Total and front/flank/rear force contributions; vertical lines locate the selected gradient-peak, force-peak and post-peak frames. (c,d) Changes in total velocity-resolved force contributions over the two intervals. The actual sampled $\tau$ values are $(-0.047,0.663,1.639)$ and $(-0.379,2.875,4.058)$, the nearest available spectral frames to the three target events. The bin values are quadrature weighted, sum to $\Delta C_D$, and reconstruct the recorded force coefficient to within \(3.2\times10^{-15}\); no time extrapolation is used.}\label{fig:assembly}
\end{figure*}

\paragraph{Separating the incident width from the response time scale.}
The fixed-Knudsen comparison shows why a larger value of $\tau_F$ need not mean a longer dimensional waiting time: $\tau$ itself contains the Mach-dependent shock speed. We therefore distinguish the force--gradient lag from the force-peak time and define
\begin{equation}\label{eq:acousticlag}
\begin{aligned}
\Delta\tau&=S(t_F-t_g)/D,\\
\Delta\vartheta_2&=a_2(t_F-t_g)/D
=\frac{\sqrt{T_2/T_1}}{M_s}\Delta\tau,\\
a_2&=\sqrt{\gamma RT_2}.
\end{aligned}
\end{equation}
Here $t_g$ is the maximum of the matched-control pressure-gradient proxy. The reference $a_2$ is the equilibrium post-shock sound speed, not an assertion of a locally equilibrated or acoustically propagating disturbance throughout the kinetic flow. Using $D/a_2$ compares the delay against a body-scale post-shock communication time, whereas $\delta/S$ characterizes the duration of the incident transition.\cite{parmar2012equation,behrendt2022force} Their ratio is $(\delta/D)(a_2/S)$; changing Mach number changes both this ratio and the incident and post-shock molecular states.

Figure~\ref{fig:scaling}(a) shows the acoustically normalized lag, while panels (b,c) show peak retention and the fixed-Knudsen load histories. Across the original nine cases, the acoustic normalization produces a more compact thickness-dependent trend. The frozen descriptive fit is
\begin{equation}\label{eq:lagfit}
\Delta\vartheta_2\simeq -0.1372+0.5318\,\delta_{10-90}/D.
\end{equation}
This is an empirical summary over the sampled range, not a force model or a thin-front asymptotic law. In particular, extrapolation below $\delta_{10-90}/D\simeq0.258$ gives negative values and is not justified by the fit.

The two additional $M_s=5$ calculations test Eq.~\eqref{eq:lagfit} without refitting its coefficients. For $\mathrm{Kn}_1=0.08$, the measured $\Delta\tau=0.316$ is below the predicted 0.483; for $\mathrm{Kn}_1=0.30$, it is 2.824 compared with 2.596. The departures are $-34.7\%$ and $+8.8\%$ relative to the predictions. Combined neighbouring-sample brackets for the two peak times give lag ranges $[0.177,0.414]$ and $[2.440,3.328]$, respectively. These are temporal-localization ranges, not statistical confidence intervals or complete discretization uncertainties. Only the second prediction lies within its bracket. The appropriate conclusion is therefore approximate organization by a post-shock time scale, not exact collapse or a unique acoustic mechanism. The same tests retain the fixed-Mach progression: $R_1=0.950$, 0.981 and 0.994 at $M_s=5$, $\mathrm{Kn}_1=0.08$, 0.15 and 0.30.

Physically, the centreline incident gradient measures the steepest part of the undisturbed input. The cylinder force instead integrates momentum exchange over surfaces experiencing different incident states and different collision and wall-interaction histories. A broader input can sustain this redistribution after the gradient maximum, while shock strength changes the post-shock response scale. The timing data identify these coupled dependences; the signed kinetic budgets below identify the exchanges that actually continue to increase or subsequently reduce the force.

\subsection{Molecular velocity-space assembly of the wall load}

The flow similarity demonstrated earlier extends to velocity space. Figure~\ref{fig:incident}(a) illustrates the departure of the incident streamwise distribution from its matched local Maxwellian. When parameterized by the density progress \(\chi = (\rho - \rho_1)/(\rho_2 - \rho_1)\), the four \(M_s=2\) incident shocks exhibit a high degree of collapse in temperature anisotropy and distribution departure [Fig.~\ref{fig:incident}(b,c)]. The non-equilibrium effects are strongest through the leading and middle portions of the front, and weaken toward \(\chi = 0.9\). Thus, changing \(\mathrm{Kn}_1\) chiefly changes how much of this common non-equilibrium structure fits across the cylinder. These distributions specify the molecular input; the wall-force partition is resolved separately below. The velocity-resolved force increments in Fig.~\ref{fig:assembly} connect the two: the load rise and decay are assembled over a broad range of molecular velocities, indicating collective momentum redistribution.

\paragraph{From molecular populations to a signed momentum budget.}
An unweighted departure from a Maxwellian does not by itself measure the contribution to drag. The relevant diagnostic is the signed momentum flux in Eq.~\eqref{eq:force}. Let $s$ denote the front, combined flanks, or rear sector, and let $+$ and $-$ denote incident and emitted molecules, respectively, with respect to the gas-domain outward normal. A streamwise velocity-bin contribution can be written as
\begin{equation}\label{eq:bins}
J_{s,b}^{\pm}(t)=\frac{1}{q_2D}
\int_{\partial C_s}\!\int_{\xi_x\in b,\,\pm\boldsymbol\xi\cdot\boldsymbol n_g>0}
\xi_x(\boldsymbol\xi\cdot\boldsymbol n_g) f_w\,d\boldsymbol\xi\,ds .
\end{equation}
It follows directly that $C_D=\sum_{s,b,\pm}J_{s,b}^{\pm}$ and that the change between any two recorded times equals the sum of the corresponding changes in these contributions. The discrete bins already contain velocity-quadrature weights. Incoming and emitted contributions are signed streamwise momentum transfers, not fractions of a positive particle count. Diffuse re-emission is constrained by wall temperature and local mass balance, so it must remain in the momentum budget even when the wall temperature is constant.

Figure~\ref{fig:assembly} evaluates this identity for $M_s=2$ and $\mathrm{Kn}_1=0.15,0.50$. At $\mathrm{Kn}_1=0.15$, from the saved frame near $t_g$ to that near $t_F$, $C_D$ increases by 0.557. The front contributes $+0.323$, the flanks $+0.269$, and the rear $-0.036$. In the same interval the incident and emitted parts contribute $+0.363$ and $+0.193$. Thus the force is still increasing after the incident-gradient maximum because front and flank momentum transfer continue to develop together, outweighing the rear contribution. This is not simply a handover from a finished front response to an independently delayed flank response.

During the following approximately one-transit-time interval, the signed changes are $-0.109$, $-0.032$ and $-0.094$ for the front, flanks and rear, giving a total decrease of 0.234. Front-side reduction and increased rear-side cancellation both participate in the peak decay. For the broader $\mathrm{Kn}_1=0.50$ case, the analogous rise is 1.244, followed by a much smaller decrease of 0.028; both the incident and emitted momentum budgets are already comparatively persistent near the maximum. This supports the observed change from a distinct peak to a broad plateau without identifying a new steady-state overshoot ratio. The lower panels show that these increments and decrements are distributed over several molecular-velocity bins. Summing the bins reproduces the force change, whereas inspecting a few fast molecules or the magnitude of $f-f_M$ alone does not close that budget.

Near-wall distributions provide supporting, rather than substitutive, evidence. At approximately centre arrival, the relative $L_1$ departure from a matched local Maxwellian is 5.07\%, 17.06\% and 0.0084\% at the front, upper flank and rear for $\mathrm{Kn}_1=0.03$, compared with 12.80\%, 16.09\% and 0.56\% for $\mathrm{Kn}_1=0.15$. The gas-cell samples are about $0.125\lambda_1$ from the wall in both cases, not at identical distance divided by $D$. These observations do not show uniform strengthening of nonequilibrium with Knudsen number, and the one-dimensional marginals remain relatively close to Maxwellian shapes. They instead emphasize directional and spatial heterogeneity. Local distributions, HoT fields and the wall-force budgets describe different aspects of the same solution; only the wall-trace momentum budget directly partitions the load.

The resulting interpretation is a finite-duration incident input combined with spatially distributed, time-dependent momentum exchange. The diagnostic identities identify which surface and velocity contributions grow and decay, but do not separately isolate collision relaxation, wall accommodation and propagation as independent causes. Along the present parameter paths, $\mathrm{Kn}_1$ changes collision transport as well as thickness, and $M_s$ changes the thermodynamic state and time scales. This is why the empirical normalization organizes the response without determining it uniquely.

\section{Conclusions}\label{sec:conclusions}

A finite-width shock does more than change the magnitude of nanoscale-cylinder loading: it changes the way the load is assembled. Thin fronts, with \(\delta_{10-90}/D \simeq 0.22 - 0.25\), produce an impulsive response whose maximum is locked to the incident pressure-gradient maximum. The onset of delay is already visible at \(\delta_{10-90}/D = 0.668\). For body-spanning and broader fronts, the peak follows the gradient by an increasing fraction of a shock width and evolves into a broad plateau-like response. This ordering is shared by the \(M_s = 2,3\) sequences, and is supported by equal-post-peak retention measurements.

Wall-normal momentum transfer carries 77--88\% of the \(M_s = 2\) maxima, but molecules over a broad incident-velocity range participate. The velocity-resolved budgets connect the evolving molecular population to the wall load. The force consequently reflects the finite-width incident distribution rather than a single local jump in the undisturbed flow.

Shock strength changes both the load scale and the reference clock. In the original \(M_s = 2,3\) pairs, the dimensional maximum rises by factors of 3.49--3.56 at fixed Knudsen number. Extending the \(\mathrm{Kn}_1 = 0.15\) sequence to \(M_s = 5,7\) gives force-peak times of 1.067 and 1.567 in shock-transit units, but the peak in common upstream acoustic units, \(a_1(t_F-t_0)/D=\tau_F/M_s\), is not monotonic across the four Mach numbers. Peak retention is likewise sensitive to the comparison interval. These results show that the cross-Mach timing cannot be explained by shock thickness alone, while within each fixed-Mach sequence the loading still evolves from a nearly synchronous impulsive response to a delayed, persistent plateau as \(\delta/D\) increases.

The post-shock acoustic normalization provides a common clock for cross-Mach comparison. The shock-transit time \(\tau=S(t-t_0)/D\) shortens with increasing \(M_s\), so that \(\tau_F\) values at different Mach numbers are not directly comparable; using the upstream acoustic time \(a_1(t_F-t_0)/D=\tau_F/M_s\), the force-peak times for the four Mach numbers fall onto an approximate common trend: \(\tau_F/M_s=0.319,\ 0.235,\ 0.213,\) and \(0.224\) for \(M_s=2,3,5,7\), respectively. The first three decrease monotonically, while \(M_s=7\) rises slightly, giving an approximate plateau rather than strict collinearity. This indicates that the cross-Mach peak delay is organized primarily by the post-shock acoustic time scale, with finite departures introduced by Mach-dependent molecular state changes and post-shock thermodynamics.

The signed molecular budgets further explain this timing. During the lag interval, the front and flank grow concurrently rather than one sector dominating; the post-peak decay receives contributions from multiple sectors. Thus incident thickness organizes the fixed-Mach response; across Mach numbers, the acoustic clock yields an approximate common trend, while Mach-dependent state changes and distributed momentum exchange make the timing depend on more than thickness alone.

\section*{Data availability}
The data that support the findings of this study are available from the corresponding author upon reasonable request.

\bibliography{references}

@article{torrilhon2004shock,
  author = {Torrilhon, Manuel and Struchtrup, Henning},
  title = {Regularized 13-moment equations: shock structure calculations and comparison to Burnett models},
  journal = {Journal of Fluid Mechanics}, volume = {513}, pages = {171--198}, year = {2004},
  doi = {10.1017/S0022112004009917}
}

@article{glazer2011reflection,
  author = {Glazer, E. and Sadot, O. and Hadjadj, A. and Chaudhuri, A.},
  title = {Velocity scaling of a shock wave reflected off a circular cylinder},
  journal = {Physical Review E}, volume = {83}, pages = {066317}, year = {2011},
  doi = {10.1103/PhysRevE.83.066317}
}

@article{parmar2009model,
  author = {Parmar, Manoj and Haselbacher, Andreas and Balachandar, Sivaramakrishnan},
  title = {Modeling of the unsteady force for shock--particle interaction},
  journal = {Shock Waves}, volume = {19}, pages = {317--329}, year = {2009},
  doi = {10.1007/s00193-009-0206-x}
}

@article{parmar2012equation,
  author = {Parmar, M. and Haselbacher, A. and Balachandar, S.},
  title = {Equation of motion for a sphere in non-uniform compressible flows},
  journal = {Journal of Fluid Mechanics}, volume = {699}, pages = {352--375}, year = {2012},
  doi = {10.1017/jfm.2012.109}
}

@article{ling2011unsteady,
  author = {Ling, Y. and Haselbacher, A. and Balachandar, S.},
  title = {Importance of unsteady contributions to force and heating for particles in compressible flows},
  journal = {International Journal of Multiphase Flow}, volume = {37}, number = {9}, pages = {1026--1044}, year = {2011},
  doi = {10.1016/j.ijmultiphaseflow.2011.07.001}
}

@article{lofthouse2007continuum,
  author = {Lofthouse, Andrew J. and Boyd, Iain D. and Wright, Michael J.},
  title = {Effects of continuum breakdown on hypersonic aerothermodynamics},
  journal = {Physics of Fluids}, volume = {19}, pages = {027105}, year = {2007},
  doi = {10.1063/1.2710289}
}

@article{zhou2006molecular,
  author = {Zhou, Dong and Cetinkaya, Cetin},
  title = {Molecular-level mechanisms of nanoparticle detachment in laser-induced plasma shock waves},
  journal = {Applied Physics Letters}, volume = {88}, pages = {173109}, year = {2006},
  doi = {10.1063/1.2198817}
}

@article{li2019plume,
  author = {Li, Yang and Ren, Depeng and Bo, Zhigang and Huang, Wei and Ye, Qing and Cui, Yuhong},
  title = {Gas-particle two-way coupled method for simulating the interaction between a rocket plume and lunar dust},
  journal = {Acta Astronautica}, volume = {157}, pages = {123--133}, year = {2019},
  doi = {10.1016/j.actaastro.2018.12.024}
}

@article{zeng2023unsteady,
  author = {Zeng, Jianan and Su, Wei and Wu, Lei},
  title = {General synthetic iterative scheme for unsteady rarefied gas flows},
  journal = {Communications in Computational Physics}, volume = {34}, pages = {173--207}, year = {2023},
  doi = {10.4208/cicp.OA-2023-0068}
}

@article{zeng2023polyatomic,
  author = {Zeng, Jianan and Yuan, Ruifeng and Zhang, Yanbing and Li, Qi and Wu, Lei},
  title = {General synthetic iterative scheme for polyatomic rarefied gas flows},
  journal = {Computers \& Fluids}, volume = {265}, pages = {105998}, year = {2023},
  doi = {10.1016/j.compfluid.2023.105998}
}

@article{sun2005drag,
  author = {Sun, M. and Saito, T. and Takayama, K. and Tanno, H.},
  title = {Unsteady drag on a sphere by shock wave loading},
  journal = {Shock Waves}, volume = {14}, number = {1}, pages = {3--9}, year = {2005},
  doi = {10.1007/s00193-004-0235-4}
}

@article{behrendt2022force,
  author = {Behrendt, Jacob and Balachandar, S. and Garno, Joshua and McGrath, Thomas P.},
  title = {Modeling of shock-induced force on an isolated particle in water and air},
  journal = {Physics of Fluids}, volume = {34}, number = {1}, pages = {016108}, year = {2022},
  doi = {10.1063/5.0067801}
}

@inproceedings{parmar2009prediction,
  author = {Parmar, M. K. and Haselbacher, A. and Balachandar, S.},
  title = {Prediction and modeling of shock-particle interaction},
  booktitle = {47th AIAA Aerospace Sciences Meeting Including the New Horizons Forum and Aerospace Exposition},
  publisher = {American Institute of Aeronautics and Astronautics},
  address = {Orlando, Florida}, year = {2009}, note = {AIAA Paper 2009-1124},
  doi = {10.2514/6.2009-1124}
}

@article{alsmeyer1976density,
  author = {Alsmeyer, H.},
  title = {Density profiles in argon and nitrogen shock waves measured by the absorption of an electron beam},
  journal = {Journal of Fluid Mechanics}, volume = {74}, number = {3}, pages = {497--513}, year = {1976},
  doi = {10.1017/S0022112076001912}
}

@article{boyd1993rotation,
  author = {Boyd, I. D.},
  title = {Temperature dependence of rotational relaxation in shock waves of nitrogen},
  journal = {Journal of Fluid Mechanics}, volume = {246}, pages = {343--360}, year = {1993},
  doi = {10.1017/S0022112093000163}
}

@article{mottsmith1951shock,
  author = {Mott-Smith, H. M.},
  title = {The solution of the {Boltzmann} equation for a shock wave},
  journal = {Physical Review}, volume = {82}, number = {6}, pages = {885--892}, year = {1951},
  doi = {10.1103/PhysRev.82.885}
}

@article{bgk1954model,
  author = {Bhatnagar, P. L. and Gross, E. P. and Krook, M.},
  title = {A model for collision processes in gases. {I}. Small amplitude processes in charged and neutral one-component systems},
  journal = {Physical Review}, volume = {94}, number = {3}, pages = {511--525}, year = {1954},
  doi = {10.1103/PhysRev.94.511}
}

@article{rykov1975model,
  author = {Rykov, V. A.},
  title = {A model kinetic equation for a gas with rotational degrees of freedom},
  journal = {Fluid Dynamics}, volume = {10}, number = {6}, pages = {959--966}, year = {1975},
  doi = {10.1007/BF01023275}
}

@article{su2020convergence,
  author = {Su, Wei and Zhu, Lianhua and Wu, Lei},
  title = {Fast convergence and asymptotic preserving of the general synthetic iterative scheme},
  journal = {SIAM Journal on Scientific Computing}, volume = {42}, number = {6}, pages = {B1517--B1540}, year = {2020},
  doi = {10.1137/20M132691X}
}

@article{zhu2021nonlinear,
  author = {Zhu, Lianhua and Pi, Xingcai and Su, Wei and Li, Zhi-Hui and Zhang, Yonghao and Wu, Lei},
  title = {General synthetic iterative scheme for nonlinear gas kinetic simulation of multi-scale rarefied gas flows},
  journal = {Journal of Computational Physics}, volume = {430}, pages = {110091}, year = {2021},
  doi = {10.1016/j.jcp.2020.110091}
}

@article{loth2008drag,
  author = {Loth, E.},
  title = {Compressibility and rarefaction effects on drag of a spherical particle},
  journal = {AIAA Journal}, volume = {46}, number = {9}, pages = {2219--2228}, year = {2008},
  doi = {10.2514/1.28943}
}

@article{capecelatro2024review,
  author = {Capecelatro, Jesse and Wagner, Justin L.},
  title = {Gas--particle dynamics in high-speed flows},
  journal = {Annual Review of Fluid Mechanics}, volume = {56}, pages = {379--403}, year = {2024},
  doi = {10.1146/annurev-fluid-121021-015818}
}
\end{document}